\documentclass[conference]{IEEEtran}
\IEEEoverridecommandlockouts

\usepackage{cite}
\usepackage{amsmath,amssymb,amsfonts}
\usepackage{algorithmic}
\usepackage{algorithm}
\usepackage{tikz}
\usetikzlibrary{arrows.meta,positioning}
\usepackage{graphicx}
\usepackage{textcomp}
\usepackage{xcolor}
\usepackage{booktabs}
\usepackage{multirow}
\usepackage{array}
\usepackage{url}
\usepackage{eso-pic}

\def\BibTeX{{\rm B\kern-.05em{\sc i\kern-.025em b}\kern-.08em
    T\kern-.1667em\lower.7ex\hbox{E}\kern-.125emX}}

\begin{document}

\title{Priority-Aware Cooperative Semantic Communication for Resource-Constrained Edge Networks}

\author{
\IEEEauthorblockN{
Omm Swarup\IEEEauthorrefmark{1}\IEEEauthorrefmark{2},
Truptiranjan Rout\IEEEauthorrefmark{1}
}
\IEEEauthorblockA{
Department of Electronics and Communication Engineering,\\
\IEEEauthorrefmark{1}National Institute of Technology Rourkela, Odisha, India
}
\IEEEauthorblockA{
\IEEEauthorrefmark{2}Indian Institute of Technology Madras, Chennai, Tamil Nadu, India\
}

\IEEEauthorblockA{Email: 125ei0038@nitrkl.ac.in, 24f2000745@ds.study.iitm.ac.in, 125ec0028@nitrkl.ac.in}

}

\maketitle

\AddToShipoutPictureFG*{%
    \AtPageUpperLeft{%
        \put(0,-30){%
            \makebox[\paperwidth][c]{%
                \textcolor{gray!80!black}{%
                    \small\itshape
                    Preliminary Version --- For Author Review Only
                }%
            }%
        }%
    }%
}

\begin{abstract}
Sending raw, high-resolution camera images over low-power wireless networks is difficult due to limited bandwidth, duty-cycle restrictions, and packet loss. We present an end-to-end framework for edge devices, such as Raspberry Pi, that extracts meaningful information and sends it based on priority. It uses YOLO object detection at $640\times640$ and $1280\times1280$ resolutions, with class-based fusion and confidence filtering. Mobile Segment Anything Model (MobileSAM, \texttt{ViT-Tiny} backbone) then turns bounding boxes into pixel-level Regions of Interest (ROIs). The system also creates $64\times64$ thumbnails and JSON metadata. Objects are grouped into three priorities: Priority~1 (Critical: full ROI + JSON, 10,000~bytes), Priority~2 (High: compressed ROI + JSON, 1,297~bytes), and Priority~3 (Routine: JSON only, 277~bytes). We test rateless-coded transmission with direct (\texttt{TX-RX}), one-helper (\texttt{TX-H-RX}), and two-helper (\texttt{TX-H-H-RX}) setups under a 1\% source duty cycle. Helper setups reduce recovery time across all three priority levels.
\end{abstract}


\section{Introduction}
Distributed visual monitoring systems use cameras and edge sensor networks to gather useful information from their surroundings. When resources are limited, wireless links may suffer from low bandwidth, weak signals, duty-cycle limits, and packet loss. Sending full images over such links can cause long delays and high communication overhead, especially when only a small part of the image matters for the task.

Semantic communication solves this problem by sending only task-related information instead of complete raw data. An edge node can detect objects, separate them from the background, and choose what to send based on their importance. Possible uses include industrial safety, infrastructure monitoring, and emergency reporting, where critical events such as fire or smoke may need more visual detail than routine ones. These examples show the framework's scope; they are not additional detection tasks we evaluated.

Earlier work by Das et al.~\cite{das2026semantic} on adaptive semantic transmission sends text labels, compressed ROIs, or full ROIs based on edge-classifier confidence, with the aim of preserving the classification accuracy at the receiver. Singh and Borkotoky~\cite{singh2026d2d} study device-to-device cooperation to spread updates faster over duty-cycle-limited LoRaWAN networks. In contrast, our framework chooses what to send based on application-defined importance and tests cooperative delivery of different payload sizes. Priority is not the same as classification confidence: even a confidently detected critical event may need detailed visual evidence. We evaluate payload recovery, not receiver-side classification accuracy or large-scale broadcasting.

In this paper, we propose a \textbf{Semantic AI Detection, Segmentation, and Priority-Aware Communication Framework} for resource-constrained edge networks. Our main contributions are:
\begin{enumerate}
    \item \textbf{Multi-Resolution Detection and Pixel-Level Semantic Extraction:} A 10-class YOLO detector (\texttt{YOLO-10}) supports two resolutions ($640\times640$ and $1280\times1280$) with class-based fusion and confidence filtering. MobileSAM (\texttt{ViT-Tiny} backbone) then creates foreground Regions of Interest (ROIs), $64\times64$ thumbnails, and JSON metadata.
    \item \textbf{Three-Tier Semantic Priority Mapping:} Application-based priority decides what is sent: P1 (full ROI + JSON, 10,000~bytes), P2 (compressed ROI + JSON, 1,297~bytes), or P3 (JSON only, 277~bytes).
    \item \textbf{Rateless-Coded Cooperative Communication Evaluation:} We measure recovery time, decoding time, CRC failures, and CPU/RAM use for direct and helper-assisted setups under a 1\% source duty cycle.
\end{enumerate}

\section{Proposed Semantic AI Architecture}
\label{sec:architecture}

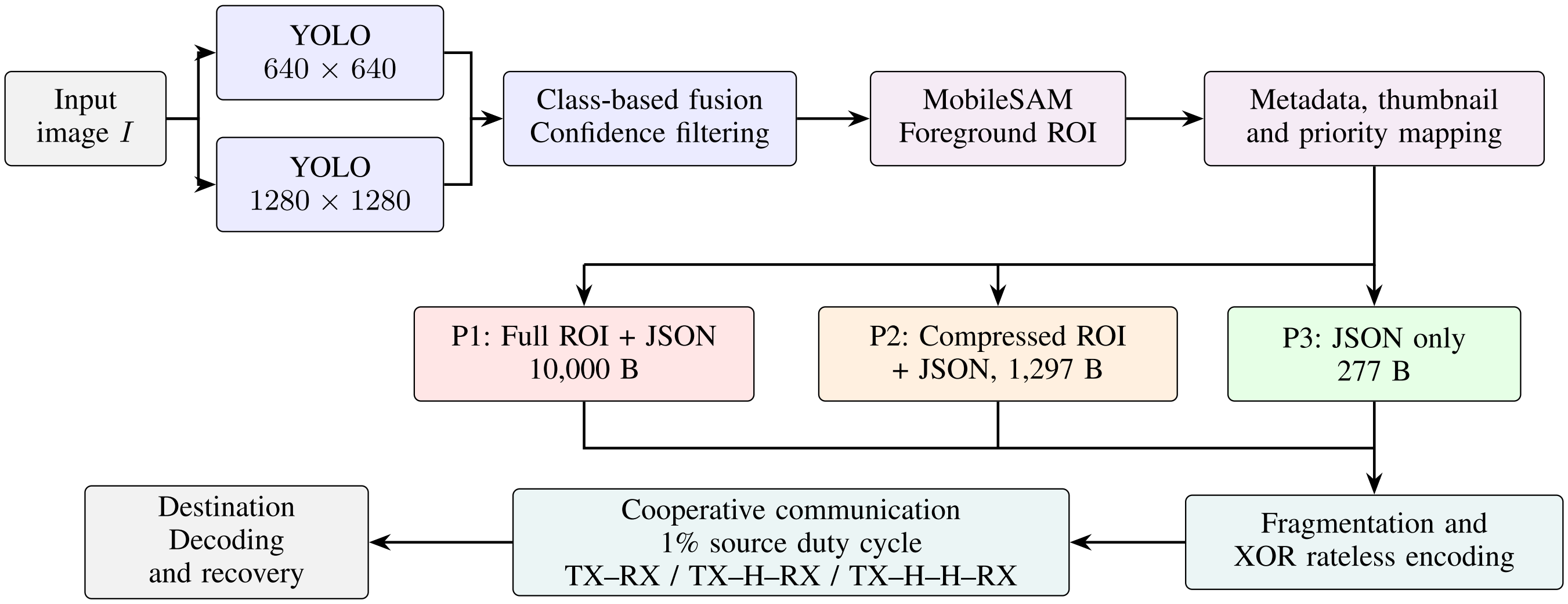
\begin{figure*}[!t]
\centering
\resizebox{0.98\textwidth}{!}{%
\begin{tikzpicture}[font=\small, >=Stealth,
 b/.style={draw,rounded corners=2pt,align=center,minimum height=10mm,inner sep=3pt},
 a/.style={->,thick}]
\node[b,fill=gray!10,text width=15mm] (i) at (0,0) {Input\\image $I$};
\node[b,fill=blue!8,text width=22mm] (d1) at (2.6,0.7) {YOLO\\$640\times640$};
\node[b,fill=blue!8,text width=22mm] (d2) at (2.6,-0.7) {YOLO\\$1280\times1280$};
\node[b,fill=blue!8,text width=29mm] (f) at (6,0) {Class-based fusion\\Confidence filtering};
\node[b,fill=violet!8,text width=25mm] (m) at (9.7,0) {MobileSAM\\Foreground ROI};
\node[b,fill=violet!8,text width=34mm] (p) at (13.7,0) {Metadata, thumbnail\\and priority mapping};
\node[b,fill=red!10,text width=34mm] (p1) at (5.3,-2.5) {P1: Full ROI + JSON\\10,000 B};
\node[b,fill=orange!12,text width=36mm] (p2) at (9.7,-2.5) {P2: Compressed ROI\\+ JSON, 1,297 B};
\node[b,fill=green!10,text width=29mm] (p3) at (13.7,-2.5) {P3: JSON only\\277 B};
\node[b,fill=teal!8,text width=38mm] (enc) at (13.7,-4.5) {Fragmentation and\\XOR rateless encoding};
\node[b,fill=teal!8,text width=57mm] (ch) at (7.5,-4.5) {Cooperative communication\\1\% source duty cycle\\TX--RX / TX--H--RX / TX--H--H--RX};
\node[b,fill=gray!10,text width=28mm] (rx) at (1.5,-4.5) {Destination\\Decoding and recovery};
\draw[a] (i.east) -- (1.2,0) |- (d1.west);
\draw[a] (i.east) -- (1.2,0) |- (d2.west);
\draw[a] (d1.east) -- (4.1,0.7) |- (f.west);
\draw[a] (d2.east) -- (4.1,-0.7) |- (f.west);
\draw[a] (f) -- (m); \draw[a] (m) -- (p);
\draw[thick] (p.south) -- (13.7,-1.55) -- (5.3,-1.55);
\foreach \x/\n in {5.3/p1,9.7/p2,13.7/p3}{\draw[a] (\x,-1.55) -- (\n.north);}
\draw[thick] (p1.south) -- (5.3,-3.5) -- (13.7,-3.5);
\draw[thick] (p2.south) -- (9.7,-3.5);
\draw[a] (p3.south) -- (enc.north);
\draw[a] (enc) -- (ch); \draw[a] (ch) -- (rx);
\end{tikzpicture}}
\caption{End-to-end architecture of the proposed priority-aware cooperative semantic communication framework. Payload sizes denote the representative experimental configurations.}
\label{fig:architecture}
\end{figure*}

Fig.~\ref{fig:architecture} illustrates the proposed framework, and Algorithm~\ref{alg:proposed} summarizes its processing stages. Here, $b_e$ is the bounding box, $Q_e$ is the thumbnail, and $\mathcal Z_e$ denotes received coded fragments.

\subsection{System Model and Semantic Representation}
Consider an edge source, a destination, and a set of $h\in\{0,1,2\}$ helper nodes. For an input image $I\in\mathbb{R}^{H\times W\times 3}$, the detection stage is represented by
\begin{equation}
\mathcal{D}(I)=\operatorname{Fuse}(D_{640}(I),D_{1280}(I)),
\end{equation}
where fusion follows the class assignments described below. For a detected object $e$, let $M_e$ denote its binary segmentation mask and $R_e$ the foreground ROI obtained by masking and cropping the image. Let $J_e$ denote its serialized metadata and $\pi(e)\in\{1,2,3\}$ its application-defined priority. The semantic representation is
\begin{equation}
S_e=\begin{cases}
(J_e,R_e), & \pi(e)=1,\\
(J_e,\mathcal{C}(R_e)), & \pi(e)=2,\\
J_e, & \pi(e)=3,
\end{cases}
\end{equation}
where $\mathcal{C}$ denotes compression. The serialized payload length is $B_e=|S_e|$ bytes. The communication benchmarks use representative fixed lengths of 10,000, 1,297, and 277 bytes; these are not universal sizes for all observations. Priority determines representation fidelity, not a demonstrated queue scheduling or preemption policy.

\subsection{Deep Learning Detection Engine and Multi-Resolution Inference}
The detection module uses the You Only Look Once (YOLO) framework \cite{yolo}. We evaluate a 10-class detector (\texttt{YOLO-10}) trained for the original wildlife monitoring task. It can be adapted to other visual monitoring tasks with suitable training and class assignment. To balance speed and small-object detection on edge hardware, the pipeline supports two resolutions:
\begin{itemize}
    \item \textbf{$640\times640$ input resolution:} Used for large, prominent objects to achieve lower computational complexity and faster inference.
    \item \textbf{$1280\times1280$ input resolution:} Used for smaller or distant objects to provide higher spatial resolution and improved detection accuracy.
\end{itemize}
For \texttt{YOLO-10}, inference uses an input size of $1280\times1280$ with an initial confidence threshold of $0.10$, followed by post-processing filtering at $0.25$.

\subsection{Detection Filtering, Class-Based Fusion, and Post-Processing}
After inference, we extract class labels, confidence scores, and bounding box coordinates, keeping only the 10 evaluation classes. Results from both models are merged using \textit{class-based fusion}: each model detects only its assigned classes, which avoids conflicts between them. Detections from the 10-class model with confidence below 0.25 are removed. The remaining scores are saved as metadata for later decisions.

\subsection{Role of MobileSAM in Pixel-Level ROI Extraction}
YOLO gives bounding boxes, but rectangular crops include extra background that wastes wireless bandwidth. To remove it, we use Mobile Segment Anything Model (MobileSAM) \cite{mobilesam} for segmentation. It is implemented in \texttt{segment.py} with a \texttt{ViT-Tiny} (\texttt{vit\_t}) backbone and the pretrained \texttt{mobile\_sam.pt} checkpoint.

This converts coarse rectangular detections into accurate object-level semantic representations, improving localization quality and reducing redundant visual data prior to transmission.

\subsection{Semantic Priority Assignment, Thumbnails, and Metadata}
Each detected object or observation is assigned a semantic priority according to application-specific requirements. Table~\ref{tab:priority_tiers} describes the three representation tiers and illustrative applications. The communication experiments evaluate the corresponding payload sizes rather than detection performance on these illustrative events. 

\begin{table}[htbp]
\caption{Semantic Priority Tiers and Payload Configurations}
\label{tab:priority_tiers}
\centering
\resizebox{\columnwidth}{!}{%
\begin{tabular}{@{}clll@{}}
\toprule
\textbf{Priority} & \textbf{Purpose} & \textbf{Illustrative Events} & \textbf{Payload (Size)} \\
\midrule
P1 & Critical & Fire, smoke & Complete ROI + JSON (10,000 B) \\
P2 & High Importance & Safety violations & Compressed ROI + JSON (1,297 B) \\
P3 & Routine & Normal observations & JSON only (277 B) \\
\bottomrule
\end{tabular}%
}
\end{table}

For a low-cost preview at the receiver, each ROI is resized to a $64\times64$ pixel thumbnail.

\begin{algorithm}[!t]
\caption{Priority-Aware Cooperative Semantic Communication}
\label{alg:proposed}
\small
\begin{algorithmic}[1]
\REQUIRE Image $I$, fragment length $L$, helpers $h\in\{0,1,2\}$
\ENSURE Recovered semantic payloads $\hat S_e$
\STATE $D_1\gets D_{640}(I)$; $D_2\gets D_{1280}(I)$
\STATE $\mathcal D\gets\operatorname{Filter}(\operatorname{Fuse}(D_1,D_2))$
\FOR{each detected object $e\in\mathcal D$}
\STATE $M_e\gets\operatorname{MobileSAM}(I,b_e)$
\STATE $R_e\gets\operatorname{Crop}(I\odot M_e,b_e)$
\STATE $Q_e\gets\operatorname{Resize}(R_e,64,64)$
\STATE $J_e\gets\operatorname{Metadata}(e)$
\STATE $\pi(e)\gets\operatorname{AssignPriority}(e)$
\IF{$\pi(e)=1$}
\STATE $S_e\gets(J_e,R_e)$
\ELSIF{$\pi(e)=2$}
\STATE $S_e\gets(J_e,\mathcal C(R_e))$
\ELSE
\STATE $S_e\gets J_e$
\ENDIF
\STATE $B_e\gets|S_e|$; $K\gets\lceil B_e/L\rceil$
\STATE $\{x_i\}_{i=1}^K\gets\operatorname{Fragment}(S_e,L)$
\STATE Generate coded fragments $z_j=\bigoplus_{i\in\mathcal A_j}x_i$
\STATE Transmit using topology $h$ at 1\% source duty cycle
\STATE $\hat S_e\gets\operatorname{RatelessDecode}(\mathcal Z_e)$
\ENDFOR
\RETURN $\{\hat S_e\}$
\end{algorithmic}
\end{algorithm}

\section{Rateless-Coded Communication Evaluation}
\label{sec:comm_eval}

\subsection{Experimental Topologies and Channel Scenarios}
To test semantic transmission over lossy, limited wireless links, we used rateless coding \cite{luby} for all three payloads: P1 (10,000~bytes), P2 (1,297~bytes, 87.03\% smaller than P1), and P3 (277~bytes, 97.23\% smaller than P1). We compared three setups: direct (\texttt{TX-RX}), one-helper relay (\texttt{TX-H-RX}), and two-helper relay (\texttt{TX-H-H-RX}), under a 1\% transmission duty cycle at the source.

\subsection{Rateless Representation and Evaluation Metric}
For an XOR-based rateless representation, a payload of $B_e$ bytes can be partitioned into $K=\lceil B_e/L\rceil$ source fragments of length $L$, with padding as needed. A coded fragment is expressed as
\begin{equation}
z_j=\bigoplus_{i\in\mathcal{A}_j}x_i,
\end{equation}
where $x_i$ is a source fragment and $\mathcal{A}_j$ is the selected index set. This is a general representation of XOR coding rather than a specification of the implemented degree distribution or helper scheduling. Let $T_h$ denote the measured recovery time with $h$ helpers. The relative improvement over direct transmission is defined as
\begin{equation}
\eta_h=100\frac{T_0-T_h}{T_0}\,\%.
\end{equation}

\subsection{Preliminary Evaluation}
Helper setups (\texttt{TX-H-RX}, \texttt{TX-H-H-RX}) beat direct \texttt{TX-RX} at every priority level. Smaller payloads greatly reduce delay.

\section{Discussion and Limitations}
We have not measured receiver-side task accuracy under packet loss and delay limits. The hazard examples need separate testing. The communication results show faster recovery in the tested setups, but not large-scale scalability or variation across repeated trials. Long recovery times at 1\% duty cycle rule out immediate emergency reporting. Full reproducibility also requires details on radio settings, coding parameters, helper scheduling, and timing methods.

\section{Conclusion}
\label{sec:conclusion}
We presented a semantic AI and priority-aware communication framework for resource-constrained edge networks. It combines multi-resolution YOLO detection with MobileSAM (\texttt{ViT-Tiny}) segmentation to extract foreground ROIs, create $64\times64$ thumbnails and JSON metadata, and support three priority levels (P1: 10,000~B, P2: 1,297~B, P3: 277~B). Tests under a 1\% source duty cycle show that smaller priority payloads recover faster, and helpers reduce recovery time across all three priority levels. However, recovery at 1\% duty cycle is still too slow for immediate emergency reporting. Future work includes Raspberry Pi field trials, priority switching based on link quality, and testing in other areas, including critical event monitoring.

\end{document}